\documentclass[10pt,conference]{IEEEtran} 

\newif\ifARXIV
\ARXIVtrue
\ARXIVtrue

\usepackage{amssymb}
\usepackage{balance}
\usepackage{multirow}

\usepackage{changepage}

\usepackage{graphicx}

\usepackage{tikz}
\usetikzlibrary{arrows.meta,positioning}

\usepackage[most]{tcolorbox}
\usepackage{xcolor}

\newtcolorbox{rawincidentbox}[2]{
  enhanced,
  breakable,
  colback=gray!18,
  colframe=gray!70,
  colbacktitle=gray!85,
  coltitle=white,
  boxrule=0.75pt,
  arc=1.2mm,
  left=6pt,
  right=6pt,
  top=2pt,
  bottom=2pt,
  before skip=5pt,
  after skip=5pt,
  fonttitle=\bfseries\small,
  title={#2 \hfill \normalfont\small \textit{#1}},
}

\newtcolorbox{defbox}[1]{
  enhanced,
  breakable,
  colback=violet!8,
  colframe=violet!60,
  boxrule=0.6pt,
  arc=1mm,
  left=6pt,
  right=6pt,
  top=3pt,
  bottom=3pt,
  before skip=6pt,
  after skip=6pt,
  fonttitle=\bfseries\small,
  title={Definition: #1},
}

\usepackage{enumitem}

\usepackage{amsmath}
\usepackage{array}
\usepackage{booktabs}
\usepackage{todonotes}
\usepackage{comment}
\usepackage{url}
\usepackage{hyperref}
\usepackage{soul}

\usepackage[nameinlink]{cleveref}

\crefname{figure}{Fig.}{Figs.}
\Crefname{figure}{Fig.}{Figs.}

\crefname{table}{Table}{Tables}
\Crefname{table}{Table}{Tables}

\crefname{section}{}{}
\Crefname{section}{}{}
\creflabelformat{section}{#2\S#1#3}

\crefname{subsection}{}{}
\Crefname{subsection}{}{}
\creflabelformat{subsection}{#2\S#1#3}

\crefname{equation}{Equation}{Equations}
\Crefname{equation}{Equation}{Equations}

\usepackage{graphicx}

\makeatletter
\let\MYcaption\@makecaption
\makeatother

\usepackage{silence}
\usepackage[font=footnotesize]{subcaption}

\makeatletter
\let\@makecaption\MYcaption
\makeatother

\newcommand{\eg}{\textit{e.g.},\xspace}

\newcommand{\etal}{\textit{et al.}\xspace}

\sethlcolor{yellow}

\newcommand{\StudentQuoteInline}[1]{\textit{``#1''}}

\newif\ifDEBUG
\DEBUGtrue
\DEBUGfalse

\usepackage{xspace}

\newcommand{\NumStudents}{115\xspace}
\newcommand{\InstitutionDescriptor}{a large U.S.\ research-intensive institution\xspace}

\newcommand{\PrevProjectKLOC}{30\xspace}

\newcommand{\AgenticSystemScale}{three-million-line\xspace}

\newcommand{\WorkbenchName}{Workbench\xspace}

\begin{document}

\title{Software Engineering in the Age of Delegation}

\ifARXIV
\author{
	\IEEEauthorblockN{James C. Davis, Steve France}
	\IEEEauthorblockA{Purdue University\\
		\{davisjam, sfrance1\}@purdue.edu}
	\and
	\IEEEauthorblockN{Ayaan M. Kazerouni}
	\IEEEauthorblockA{Cal Poly\\
		ayaank@calpoly.edu}
	\and
	\IEEEauthorblockN{Ayatallah M.M Ahmed, Lexy Arinze, Kirsten A. Davis}
	\IEEEauthorblockA{Purdue University\\
		\{ahmed486, larinze, kad\}@purdue.edu}
}
\else
\author{Anonymous author(s)}
\fi

\newcommand{\PA}[1]{%
  \ifDEBUG
    \todo[color=orange,inline]{PA: #1}%
  \fi
}

\newcommand{\BC}[1]{%
  \ifDEBUG
    \todo[color=cyan,inline]{BC: #1}%
  \fi
}

\newcommand{\JD}[1]{%
  \ifDEBUG
    \todo[color=green,inline]{JD: #1}%
  \fi
}

\newcommand{\TS}[1]{%
  \ifDEBUG
    \todo[color=blue,inline]{TS: #1}%
  \fi
}

\newcommand{\KD}[1]{%
  \ifDEBUG
    \todo[color=red,inline]{KD: #1}%
  \fi
}

\maketitle

\begin{abstract}
Coding agents increasingly perform software implementation, challenging what software
engineering education should teach and assess.
We propose defining engineering as exercising informed control over consequential systems
while accepting responsibility for their outcomes.
This definition shifts educational priorities from performing implementation to exercising
judgment over consequential decisions and governing delegated work.
We operationalize these priorities in a redesigned undergraduate software engineering
course enrolling \NumStudents students at \InstitutionDescriptor.
Students learn to make and defend engineering decisions through process, requirements,
specification, architecture, design, and validation, then use models and controls to
govern delegation.
An open-ended, regulation-driven project requires teams to negotiate shared specifications
and independently implement and cross-test their systems, while oral examinations assess
individual engineering judgment.
We describe the course's initial offering and identify open questions about implementation
expertise and the assessment of engineering competence.
\end{abstract}

\begin{IEEEkeywords}
Software engineering education, generative AI,
engineering judgment \& responsibility, human--AI collaboration
\end{IEEEkeywords}

\IEEEpeerreviewmaketitle

\bstctlcite{IEEEtranBSTCTL:etal}

\section{Introduction}
\label{sec:intro}


Generative AI and increasingly capable coding agents have prompted calls to reconsider
software engineering practice, the role of human engineers, and the computing curriculum
itself~\cite{hassan2025agentic, abrahao2025humans, sekharan2026nows}.
What does it mean to engineer a software system when much of its fabrication can be
delegated?
Engineering has always involved delegation; agents greatly expand its scope.
In business~\cite{simons1995control} and military~\cite{army2019missioncommand} settings,
leaders have long delegated execution while retaining responsibility for outcomes.
Agents now enable individual engineers to do the same, delegating fabrication without
relinquishing engineering responsibility.
\textbf{We propose that software engineering education should train students to exercise
informed control over delegated engineering work.}

The need for such control is increasingly apparent in industry.
Feng \etal found that experienced engineers maintained control through deliberate
delegation, while junior engineers struggled with overreliance on agents, particularly on
unfamiliar tasks~\cite{feng2026agency}.
Anecdotally, a staff software engineer at SoFi described a pattern he had observed and
heard from colleagues at Amazon, Meta, Google, and Microsoft: ``code gets merged, but
nobody is completely sure what the code does anymore''~\cite{lin2026}.
The 2026 State of Devs survey suggests the scale of this transition: respondents estimated
a median of 63\% of their code was AI-generated, while 45\% identified negative cognitive
impacts among their leading concerns~\cite{stateofdevs2026}.

%
%
These industrial developments and our own experience motivated us to redesign our
undergraduate software engineering course.
The lead instructor spent six months engaged in full-time agentic software development.
He produced a \AgenticSystemScale software system now in use at our institution, while
directly authoring or inspecting almost none of its code.
This experience led us to recognize the relevance of a systems-theoretic conception of
engineering as control, and to develop practical mechanisms for exercising that control
over delegated work.
\Cref{sec:teaching-delegation} shows the developed educational approach; \cref{sec:course-assessment}
illustrates its implementation through a semester project, oral examinations,
and an agent-mediated modeling laboratory.

In summary, we contribute:

\begin{itemize}[leftmargin=*,itemsep=2pt,topsep=3pt]
  \item \textbf{A responsibility-and-control framing} that distinguishes delegable work
    from enduring engineering responsibility.
  \item \textbf{A course design} derived from this framing, emphasizing engineering
    judgment and control over delegated work.
\end{itemize}

\begin{table*}[t]
\centering
\caption{Two perspectives on engineering.
The choice determines what engineering education should prioritize.}
\label{tab:definitions}
\footnotesize
\renewcommand{\arraystretch}{1.1}
\begin{tabular}{@{}>{\raggedright\arraybackslash}p{0.472\textwidth}
                >{\raggedright\arraybackslash}p{0.472\textwidth}@{}}
\toprule
\textbf{Problem-Solving Perspective} & \textbf{Informed-Control Perspective (advocated in this work)} \\
\midrule
``\textit{Engineering}: the profession in which a knowledge of the mathematical or physical sciences gained by
study, experience and practice is applied with \emph{judgement} to develop ways to
utilize, economically, the materials and forces of nature for the benefit of mankind.''
\hfill---ABET, quoted in \cite{reisman2025engineering}
&
The discipline of exercising \emph{informed
control}~\cite{leveson1995safeware, leveson2016engineering} over consequential systems
and \emph{accepting responsibility} for their outcomes~\cite{bugliarello1991social}.
Control requires sufficient command to understand and direct the system, evaluate
evidence, recognize failed assumptions, and intervene.
Implementation may be delegated to humans or to machine intelligence.
\hfill---Our synthesis
\\
\bottomrule
\end{tabular}
\end{table*}


\section{Background}
\label{sec:background}

\subsection{From Generative AI to Agentic Engineering}
\label{sec:agents}

Advances in generative AI~\cite{hou2024llm4se} have enabled engineers to delegate
complex software engineering work to computational
agents~\cite{li2023emergent, jin2024emergent, autocoderover}.
We use \emph{agents} to mean computational systems that perform delegated work requiring
open-ended reasoning and action, and \emph{fabrication} to mean the production or
modification of engineering artifacts, including code, specifications, tests, and models.
The declining cost of fabrication shifts engineering attention toward deciding what should
be built, establishing obligations, evaluating evidence, and governing the resulting
system~\cite{goldratt1984goal}.

Agents increasingly perform work throughout the software
lifecycle~\cite{roychoudhury2025agentic}, while software engineering education has
traditionally emphasized students performing that work
themselves~\cite{sengul2024education}.
Industry is still determining what this means for practice; educators should not simply
follow.
It is our responsibility to interpret these changes and prepare the next generation of
engineers, at times in disagreement with current practice.
Delegation instead requires engineers to establish conditions for acceptable results and
retain the ability to evaluate and intervene.

\subsection{Engineering: Problem Solving or Control?}
\label{sec:engineering}

These developments raise a more fundamental question: what is engineering, independent of
the tools and techniques available to engineers?
We propose defining engineering through the responsibilities practitioners retain as tools
evolve.

Engineering is conventionally characterized as the application of scientific knowledge
and technical judgment to solve problems.
Professional codes of ethics establish engineers' responsibility for the consequences of
their work~\cite{acm2018code}.
Accreditation criteria likewise emphasize solving complex engineering problems alongside
ethical judgment and professional responsibility~\cite{abet2026criteria}.
Yet problem-solving remains central to how engineering competence is
described~\cite{downey2012local}.

As AI agents acquire engineering capabilities, problem-solving becomes an insufficient
definition.
Agents, too, can analyze problems, develop designs, implement solutions, and evaluate
results.
What then distinguishes an engineer from an agent?
We argue that the distinction lies not in the activities performed, but in responsibility
for their consequences.

Safety engineering provides a useful foundation for this view.
Leveson's systems-theoretic approach treats safety as a control problem: enforcing
constraints on system behavior through appropriate control structures, feedback, and
intervention~\cite{leveson1995safeware, leveson2016engineering}.
From this perspective, the engineer must design, understand, and direct a (largely
automated) system, evaluate its behavior, and intervene when necessary.
Engineering entails informed control over consequential systems and responsibility for
their outcomes (\cref{tab:definitions}).
\textbf{Responsibility requires sufficient understanding and authority to evaluate and
influence consequential behavior.}


\par\vspace{0.5\baselineskip}
\noindent\textbf{Practical motivation.}
In our previous course offering, students were given a detailed specification for a
software package registry, \eg npm or Hugging Face.
One team completed the approximately \PrevProjectKLOC-KLOC project over a weekend and
earned the highest score, describing how they used a coding agent with little engineering
judgment or understanding.
Successful implementation did not demonstrate competence.

\section{Teaching Software Engineering as Delegation}
\label{sec:teaching-delegation}

Our redesigned undergraduate software engineering course emphasizes two capabilities:
engineering judgment and informed control.
Judgment concerns deciding what matters and why.
Control concerns ensuring that delegated work satisfies engineering obligations.
Traditional software engineering topics remain, but we teach them through the lens of
judgment and control.
Later units introduce delegation and agents.
The course concludes with software in operation (\Cref{tab:syllabus}).


%
\begin{table*}[t]
\centering
\caption{Syllabus organized around engineering judgment and control under delegation.}
\label{tab:syllabus}
%
%
\scriptsize
\setlength{\tabcolsep}{4pt}
\renewcommand{\arraystretch}{1.08}
\begin{tabular}{@{}>{\raggedright\arraybackslash}p{0.15\textwidth}>{\raggedright\arraybackslash}p{0.51\textwidth}>{\raggedright\arraybackslash}p{0.28\textwidth}@{}}
\toprule
\textbf{Unit} & \textbf{Engineering capability} & \textbf{Course application} \\
\midrule
Engineering foundations &
Distinguish engineering decisions from fabrication; establish team processes &
Organize project teams and responsibilities \\
Requirements &
Distinguish stakeholder desires from engineering commitments &
Interpret regulations and establish requirements \\
Specification &
Allocate responsibility; constrain consequential behavior while preserving design
freedom &
Negotiate shared specifications \\
Architecture \& design &
Compare mechanisms, dependencies, and tradeoffs using evidence &
Defend architecture and design decisions \\
Validation &
Determine what evidence supports engineering claims &
Design validation and cross-team testing \\
Delegation &
Allocate authority and establish conditions for acceptable results &
Delegate implementation to coding agents \\
Modeling &
Represent consequential properties without prescribing implementation &
Construct and analyze engineering models \\
Alignment &
Make obligations independently checkable or enforceable &
Govern agent-produced artifacts \\
Failure-aware engineering &
Diagnose failures and strengthen models and controls &
Convert recurring failures into durable controls \\
Software in the world &
Maintain informed control as systems operate and evolve &
Reason about deployed systems and changes \\
\bottomrule
\end{tabular}
\end{table*}
\subsection{Teaching Engineering Judgment, Not Implementation}

Building on project-based and inductive learning~\cite{prince2006inductive}, we teach
conventional software engineering topics through the decisions engineers must make rather
than the artifacts they produce.
Students identify alternatives, distinguish their relevant properties, and establish
evidence to justify decisions about systems they may not implement themselves.
Three examples illustrate this emphasis.

\emph{Specification} concerns the allocation of responsibility and freedom.
Students distinguish obligations from fabrication choices, deciding which unresolved
choices to constrain, delegate, or investigate further.
A specification defines acceptable implementations rather than prescribing a particular
one.

\emph{Architecture and design} concern allocating system responsibilities and selecting
mechanisms.
Students compare alternatives based on dependencies, critical paths, failure propagation,
performance, and maintainability.
When agents can readily implement competing designs, students can investigate more
alternatives before selecting and justifying a design against the system's requirements.

\emph{Validation} concerns the evidence needed to accept an implementation.
Students identify claims about the system, select tests and analyses that could support
them, and judge whether the evidence is sufficient.
Traditionally, developers could draw on their familiarity with code they had written.
When implementation is delegated, students must evaluate evidence without assuming such
familiarity.

Students implement substantial software throughout the course project, often with coding
agents.
The course does not eliminate implementation; it changes what students are expected to
learn from it.
Rather than emphasizing implementation techniques, classroom instruction focuses on the
decisions students make, the work they delegate, and the evidence they use to evaluate
results.
\Cref{sec:course-assessment} describes how we assess these capabilities.

\subsection{Teaching Control: Models, Alignment, Degrees of Freedom}

Delegation requires sufficient knowledge to direct and assess work without performing it
personally.
Because agents resolve unspecified choices, engineers must distinguish decisions they can
safely delegate from those requiring explicit constraints or independent evidence.
We teach this through models, alignment, and degrees of freedom.

\paragraph{Models}
An engineering model is a purposeful approximation that preserves the properties needed to
answer an engineering question while omitting the rest.
Languages such as UML and SysML support reasoning about structure, behavior, and
constraints~\cite{omg2017uml,omg2025sysml}.
Students identify an engineering question, determine which properties matter, and
construct a model sufficient to answer it, making important system properties inspectable
without prescribing implementation.
Prior work has used interactive modeling environments and model-based systems engineering
to develop modeling skills and systems thinking~\cite{krusche2020modeling,chandra2024mbse}.
We extend this educational purpose to delegation, using models to constrain delegated
work.
Formal modeling remains uncommon in everyday software
engineering~\cite{petre2013uml}, making it difficult to justify as a central activity in
introductory courses.
Agents may change this calculus: they reduced the effort of constructing and manipulating
models, while delegated implementation increased the value of independently checking
system properties.
We therefore integrate modeling into the engineering process rather than treating it as a
specialized technique (\Cref{sec:modeling-lab}).

\paragraph{Alignment}
Models express obligations but do not enforce them.
Alignment uses tests, static analyses, and other checks to evaluate artifacts
independently of an agent's explanations.
Yet verification establishes only what follows from the supplied model and properties: an
agent may produce a model that passes every check while misrepresenting the intended
system, omitting consequential assumptions, or preventing useful behavior.
Students must therefore judge whether models and checks express the right obligations.

\paragraph{Degrees of freedom}
Every engineering decision limits the set of possible implementations.
Models specify selected properties while deliberately leaving others unspecified.
Delegation allocates these remaining degrees of freedom: the engineer determines what must
hold while allowing the agent to choose how to satisfy it.
Over-specification needlessly restricts implementation choices; under-specification leaves
important system behavior unspecified.
Deciding which implementation choices must be constrained and which can safely remain open
is itself an exercise of engineering judgment.

\section{Course Activities and Assessment}
\label{sec:course-assessment}

We are implementing this approach in an undergraduate software engineering course with
\NumStudents students.
Three activities foreground judgment and control, each doing different work.
A semester project organized around shared specifications and reciprocal testing
\emph{elicits} engineering decisions and records them in inspectable artifacts.
Individual oral examinations \emph{assess} whether those decisions are understood by each
student rather than only by the team.
A modeling laboratory that separates agent assistance from semantic authority
\emph{examines the limits} of the evidence automated analysis produces.

The student activities and observations reported in this section were conducted under a
protocol approved by our Institutional Review Board (IRB).

\subsection{Semester Project}

\paragraph{Project organization}
The semester project asks students to translate real-world regulatory obligations into
software requirements and specifications.
Regulations establish consequential obligations but often leave implementation details
deliberately unspecified and important terms open to interpretation.
LLMs make hundreds of pages of regulatory text accessible to students, helping them
investigate obligations and interpretations that would otherwise be difficult to navigate.
Students must still exercise engineering judgment to resolve ambiguities and decide what
their systems should do.
They select from four regulatory contexts:

\begin{enumerate}[leftmargin=*,itemsep=0pt,topsep=3pt]
  \item \textbf{ADA Title II}~\cite{doj2024adaTitleII}: document accessibility.
  \item \textbf{EU AI Act}~\cite{eu2024aiAct}: AI transparency.
  \item \textbf{EU Cyber Resilience Act}~\cite{eu2024cyberResilienceAct}: product security.
  \item \textbf{SEC Disclosure Rules}~\cite{sec2023cybersecurity}: incident reporting.
\end{enumerate}

Teams of 3--5 students interpret the applicable regulation, select a tractable subset of
its obligations, and develop requirements, specifications, designs, implementations, and
evidence of compliance.
The instructor supplies neither the engineering problem nor its specification: students
must determine what to build and how.
The project has seven phases: (0)~form teams and select regulations; (1)~investigate
regulations, stakeholders, and candidate projects; (2)~establish requirements, interfaces,
and success criteria; (3--5)~complete team-defined development milestones, including
testing and validation; and (6)~demonstrate prototypes and supporting evidence.

Teams are organized into \emph{pods} according to the regulation they address.
Within each pod, teams negotiate a shared specification before implementing independently
and cross-testing one another's systems.
This structure has several desirable properties.
Negotiating regulatory ambiguities gives students practice resolving consequential
decisions.
Independent implementations expose different ways to satisfy shared requirements, while
reciprocal testing checks conformance.
Shared specifications and peer testing also make open-ended projects scalable without
requiring reference implementations.

Between Phases~1 and~2, students must resolve uncertainties from problem discovery.
Pods agree on observable behavior while teams independently choose architectures and
implementations.
Requirements, acceptance criteria, and designs can then be evaluated against regulatory
obligations and the shared specification.
At the time of submission, planning is complete, with approximately ten weeks of
development remaining.

\paragraph{Preliminary observations}
We examined the submissions for Phases~1 and~2 (30 teams) for evidence of students'
problem investigations, specifications, and design decisions.

The submissions illustrate how students translated regulatory uncertainty into explicit
engineering decisions.
In an ADA Title~II project, students initially recognized that they
\StudentQuoteInline{cannot assume that accessibility can be handled as a completely
automated pass or fail process.}
Their subsequent specification distinguished two automatically repairable checks from six
requiring human review, prohibited unsupported claims of ADA compliance, and established
acceptance tests for these restrictions.
In a Cyber Resilience Act project, students disagreed about when a manufacturer legally
``becomes aware'' of an exploited vulnerability.
Rather than resolve the legal ambiguity themselves, they required the timestamp to be
supplied by a user, preserving deterministic deadline calculations without delegating the
legal judgment to software.

The reports also exposed shortcomings in engineering judgment.
One pod declared all disagreements resolved, although a team's risk analysis
identified unresolved decisions about supported formats, checks, and thresholds.
One team's design notes (for an EU AI Act project) state that without a watermark, the
program \StudentQuoteInline{cannot conclude about the file's origins,} yet the team
specified no requirement or acceptance criterion for human review.
Across these cases, the allocation of authority between people and software, and its
translation into requirements and acceptance criteria, became inspectable---including
where that translation was incomplete (\Cref{sec:teaching-delegation}).

\subsection{Individual Oral Examinations}

\paragraph{Assessment design}
A successful project provides evidence of team performance, but two confounds complicate
assessing individual engineering competence.
First, students may rely on teammates to make consequential engineering decisions without
understanding them.
Second, students may delegate implementation to coding agents without understanding how to
evaluate the resulting system.
In either case, project success does not establish that each student can exercise informed
control over their work.

We replaced written examinations with two individual oral examinations, administered at
midsemester and at the end of the course, lasting approximately five minutes each.
Oral examinations have been studied as a means of assessing individual understanding in
software engineering courses~\cite{ohmann2025oral}, and are recommended in response to
generative AI~\cite{mitAIeducation}.
Students explain and defend consequential decisions about their project's requirements,
specification, design, and validation, regardless of who---or what---produced the
implementation.

\paragraph{Preliminary observations}
The first round of oral examinations coincides with the ICSE-SEET deadline.
Results will be included in the final manuscript.

\subsection{Modeling Laboratory}
\label{sec:modeling-lab}

\paragraph{Workbench design}
We developed the \WorkbenchName to introduce students to engineering with semantically
defined models.
Following the computer-aided software engineering tradition~\cite{fuggetta1993case}, it
draws on SysML v2 and KerML~\cite{omg2025sysml,omg2025kerml} and contemporary model-driven
environments such as BESSER~\cite{alfonso2024besser}.
It supports typed entities, state machines, synchronized events, and dimensioned
quantities.

For classroom accessibility, we provide a static client-side application requiring no
server, account, or installation, addressing usability barriers identified in modeling
education~\cite{liebel2017modeling,zschaler2025tools}.
Students construct and analyze models through a graphical interface or an existing coding
agent connected to the browser through the Chrome DevTools Protocol.
This provides natural-language interaction without requiring students to master the
modeling notation.
Crucially, interaction is separate from semantic authority: the agent translates intent
into model operations and reports results, but the Workbench's semantics determine what an
analysis concludes.

\paragraph{Laboratory exercise}
Students use the agent-assisted workbench to investigate two
design problems sharing one structure.
In the first, concurrent threads must share a limited memory budget; in the second, a
message-processing system must avoid losing acknowledged work after a failure.
Each begins with an unsafe design.
Students compare a conservative solution that restricts behavior with a refined
solution permitting greater concurrency or earlier acknowledgment.
They use the model checker to examine both whether undesirable states are excluded and
whether the system can still perform useful work: eliminating undesirable behavior is not
sufficient if the solution also eliminates desirable behavior.
In the first activity, for example, threads requiring up to 20, 24, and 27~KB of working
memory share a 48~KB budget; serializing allocations is safe but needlessly restrictive,
while a refined policy can permit the 20~KB and 27~KB allocations to
coexist---though not the 24~KB and 27~KB pair.
The exercise therefore requires students to distinguish a passing verification result
from an adequate engineering design.
For each activity, students report two distinct design approaches, articulate the
properties they established for each, and reflect on their experience designing with an
agent and its implications for software engineering.

\paragraph{Preliminary observations}
We analyzed written reports from the 64 students who completed the modeling laboratory.
Codes were developed inductively and applied consistently across the reports using LLM
assistance.

In both activities, 59\% explicitly reported checking not only that unsafe states were
excluded but that the system could still do useful work---the distinction the laboratory
exists to teach, and one that a correct model alone does not establish.
Students also described agent assistance as accelerating model construction while leaving
important decisions and verification responsibilities with them: 48\% mentioned speed,
53\% described retained human responsibility, and 33\% expressed both.
One student explained that \StudentQuoteInline{the agent could make a valid model that
did not match the actual constraint I was trying to preserve.}
Difficulties were equally concrete: some reported an agent changing a system parameter to
satisfy a failing check, and others verification results silently carried over after a
revised model failed to load.
These failures illustrate why students must inspect both the models agents construct and
the evidence produced by verification.
A passing check is not sufficient if the agent has altered a system parameter to make the
check pass, or if the result applies to an outdated model.

\subsection{Formal Evaluation Plan}
\label{sec:limitations}

We will evaluate students' ability to identify consequential decisions, allocate
responsibility, and assess evidence about delegated work.
Project artifacts will show traceability from regulatory obligations to requirements,
treatment of unresolved decisions, and adequacy of acceptance criteria.
Cross-testing will examine whether independently developed implementations satisfy shared
specifications.
Oral examinations will assess students' ability to explain and defend their
engineering decisions.
We will compare project and individual assessments to identify recurring failures of
judgment and control.

\section{Discussion}
\label{sec:discussion}

\noindent The course illustrates how a definition of engineering grounded in
responsibility and informed control (\cref{tab:definitions}) can guide educational design,
but leaves important questions about the competencies engineers must retain.
This framing emphasizes enduring responsibilities: delegating, evaluating evidence,
recognizing failed assumptions, and intervening.

\textbf{Must engineers retain implementation expertise?}
Under our informed-control framing of engineering, engineers must be competent in
requirements, specification, architecture, validation, and other activities needed to
direct and assess the production of software.
Implementation---writing the code---is the activity most plausibly fully delegable to
agents.
Must engineers still learn to code?
Historically, software abstractions have leaked: engineers sometimes need to reason about
underlying mechanisms to diagnose failures and assess
consequences~\cite{spolsky2002leaky}.
Bainbridge's ironies of automation identify a related danger: automation can remove
opportunities to develop and maintain the expertise needed for
intervention~\cite{bainbridge1983ironies}.

Consider a system that faithfully implements its specification yet fails because important
behavior was left unspecified.
Diagnosing such a failure requires reasoning in \emph{machine-space}---examining the
implemented system's behavior---and translating that understanding into
\emph{model-space}---refining the engineering models that govern subsequent
implementations.
Thus, implementation expertise may remain necessary not primarily to produce artifacts,
but to recognize when the models governing their production are inadequate.
The modeling laboratory suggests the same distinction: being able to generate a model
does not establish the ability to understand its assumptions or judge its results---the
ability to produce an artifact and the ability to evaluate it are distinct competencies.
Engineering education must therefore determine how much implementation expertise students
need to exercise informed control, and how to develop and sustain that expertise as
implementation becomes increasingly automated.

\textbf{What should count as engineering competence?}
Producing working software has long served as a proxy for competence.
This proxy is now weakened by agentic development.
Assessment must examine students' requirements, decisions, delegation, and supporting
evidence.
Projects and oral examinations can assess these abilities, but must distinguish between
work students performed themselves and work they directed and evaluated.
Both are plausible targets for assessment.

\section{Related Work}
\label{sec:related}

Recent work reconsiders human--agent division of labor across engineering processes and the
software lifecycle~\cite{roychoudhury2025agentic, hassan2025agentic, hassan2026ainative},
model-based governance and durable controls~\cite{davis2026mage, davis2026cheapcode}, and
human agency and inspection~\cite{abrahao2025humans, monperrus2026end}.
Contemporary accounts of agentic software engineering describe a shift from code
production toward specification, verification, and human
judgment~\cite{tantithamthavorn2026agentic, hassan2026agentic}.
These accounts identify where human expertise is currently needed.
We instead ask what remains when agents can perform these activities too: the enduring
responsibility to direct engineering work, evaluate its consequences, and intervene when
necessary.

Research on AI in computing education has examined opportunities and risks for student
learning~\cite{agbo2025computing}.
In software engineering education, prior work explores incorporating AI into existing
curricula~\cite{vierhauser2024emerging}, integrating it across design, implementation, and
testing~\cite{roy2025integration}, and assessing AI-assisted development through process
and reflection rather than code alone~\cite{fein2026aidd}.
Other work proposes frameworks for responsible AI integration~\cite{garousi2026guide}.
These approaches recognize that responsibility remains with the developer even as AI
assumes more engineering work.
Judgment-centered education further emphasizes verification, accountability, and evidence
of individual understanding~\cite{mahmoud2026judgment}.
We share this emphasis on judgment, but ask what that responsibility requires students to
know and do, and use the answer to reorganize software engineering education around
modeling, delegation, and alignment.

Modeling is central to education and practice in other engineering disciplines, where
physical changes are costly.
It supports prediction and design exploration~\cite{carberry2014exploring,
nagel2011teaching}.
We draw on this tradition to counter premature code fixation: students reason about system
properties and assumptions before committing to implementation.
Agentic development extends these practices to delegated work, using models to direct
implementation and evaluate its results.

\section{Conclusion}
\label{sec:conclusion}

Software engineering education should be organized around the responsibilities engineers
retain, not the activities that agents cannot yet perform.
We propose developing two complementary capabilities: judgment over consequential
decisions and informed control over delegated fabrication.
Our course shows how these objectives can organize undergraduate instruction.
Future research must determine which models and controls best support increasingly
complex delegation.

\textbf{Materials:}
The open course materials include a textbook on decision-making in software engineering,
lecture notes, slides, and the course project.
See \ifARXIV\url{https://davisjam.github.io/model-based-agentic-software-engineering/teach/index.html}\else BLINDED\fi.

\ifARXIV
\par\vspace{0.5\baselineskip}
\noindent\textbf{Acknowledgments.}
This work was supported by NSF award \#2452533.
\fi

\clearpage
\bibliographystyle{IEEEtran}
\bibliography{bib/bib}

\begin{thebibliography}{10}
\providecommand{\url}[1]{#1}
\csname url@samestyle\endcsname
\providecommand{\newblock}{\relax}
\providecommand{\bibinfo}[2]{#2}
\providecommand{\BIBentrySTDinterwordspacing}{\spaceskip=0pt\relax}
\providecommand{\BIBentryALTinterwordstretchfactor}{4}
\providecommand{\BIBentryALTinterwordspacing}{\spaceskip=\fontdimen2\font plus
\BIBentryALTinterwordstretchfactor\fontdimen3\font minus
  \fontdimen4\font\relax}
\providecommand{\BIBforeignlanguage}[2]{{%
\expandafter\ifx\csname l@#1\endcsname\relax
\typeout{** WARNING: IEEEtran.bst: No hyphenation pattern has been}%
\typeout{** loaded for the language `#1'. Using the pattern for}%
\typeout{** the default language instead.}%
\else
\language=\csname l@#1\endcsname
\fi
#2}}
\providecommand{\BIBdecl}{\relax}
\BIBdecl

\bibitem{hassan2025agentic}
A.~E. Hassan, H.~Li \emph{et~al.}, ``{Agentic Software Engineering:
  Foundational Pillars and a Research Roadmap},'' \emph{arXiv:2509.06216},
  2025.

\bibitem{abrahao2025humans}
S.~Abrah{\~a}o, J.~Grundy \emph{et~al.}, ``{Software Engineering by and for
  Humans in an AI Era},'' \emph{ACM TOSEM}, vol.~34, no.~5, 2025.

\bibitem{sekharan2026nows}
C.~N. Sekharan and G.~K. Thiruvathukal, ``{Now's the Time: Computer Science
  Must Evolve to Emphasize Software and Systems Engineering With AI},''
  \emph{Computer}, vol.~59, no.~8, pp. 117--121, 2026.

\bibitem{simons1995control}
R.~Simons, ``Control in an age of empowerment,'' \emph{Harvard Business
  Review}, vol.~73, no.~2, pp. 80--88, 1995.

\bibitem{army2019missioncommand}
{Department of the Army}, \emph{{ADP 6-0}, {Mission} {Command}: {Command} and
  {Control} of {Army} {Forces}}, U.S. Department of the Army, 2019.

\bibitem{feng2026agency}
D.~Feng, B.~Yun \emph{et~al.}, ``From junior to senior: Allocating agency and
  navigating professional growth in agentic {AI}-mediated software
  engineering,'' in \emph{{CHI}}.\hskip 1em plus 0.5em minus 0.4em\relax ACM,
  2026.

\bibitem{lin2026}
\BIBentryALTinterwordspacing
C.~Lin, ``{L}inked{I}n post on {AI}-generated code and {AI}-assisted review,''
  LinkedIn, 2026, accessed: 2026-10-08. [Online]. Available:
  \url{https://www.linkedin.com/feed/update/urn:li:activity:7506430566133723136/}
\BIBentrySTDinterwordspacing

\bibitem{stateofdevs2026}
\BIBentryALTinterwordspacing
{Devographics}, ``{State of Devs 2026},'' Online survey, 2026, accessed:
  2026-10-09. [Online]. Available: \url{https://2026.stateofdevs.com/en-US/}
\BIBentrySTDinterwordspacing

\bibitem{reisman2025engineering}
S.~Reisman, ``{Engineering? No Way},'' \emph{Computer}, 2025.

\bibitem{leveson1995safeware}
N.~G. Leveson, \emph{Safeware: system safety and computers}.\hskip 1em plus
  0.5em minus 0.4em\relax Addison-Wesley, 1995.

\bibitem{leveson2016engineering}
------, \emph{{Engineering a Safer World: Systems Thinking Applied to
  Safety}}.\hskip 1em plus 0.5em minus 0.4em\relax MIT Press, 2012.

\bibitem{bugliarello1991social}
G.~Bugliarello, ``{The Social Function of Engineering: A Current Assessment},''
  in \emph{{Engineering as a Social Enterprise}}, H.~E. Sladovich, Ed.\hskip
  1em plus 0.5em minus 0.4em\relax Washington, DC: National Academy Press,
  1991.

\bibitem{hou2024llm4se}
X.~Hou, Y.~Zhao \emph{et~al.}, ``Large language models for software
  engineering: A systematic literature review,'' \emph{ACM TOSEM}, 2024.

\bibitem{li2023emergent}
K.~Li, A.~K. Hopkins \emph{et~al.}, ``{Emergent World Representations:
  Exploring a Sequence Model Trained on a Synthetic Task},'' in \emph{{ICLR}},
  2023.

\bibitem{jin2024emergent}
C.~Jin and M.~Rinard, ``{Emergent Representations of Program Semantics in
  Language Models Trained on Programs},'' in \emph{{ICML}}, 2024.

\bibitem{autocoderover}
Y.~Zhang, H.~Ruan \emph{et~al.}, ``Autocoderover: Autonomous program
  improvement,'' in \emph{{ISSTA}}, 2024.

\bibitem{goldratt1984goal}
E.~M. Goldratt and J.~Cox, \emph{{The Goal: A Process of Ongoing
  Improvement}}.\hskip 1em plus 0.5em minus 0.4em\relax North River Press,
  1984.

\bibitem{roychoudhury2025agentic}
A.~Roychoudhury, ``{Agentic AI for Software: Thoughts from Software Engineering
  Community},'' \emph{arXiv:2508.17343}, 2025.

\bibitem{sengul2024education}
C.~Sengul, R.~Neykova \emph{et~al.}, ``Software engineering education in the
  era of conversational {AI}: Current trends and future directions,''
  \emph{Frontiers in Artificial Intelligence}, vol.~7, 2024.

\bibitem{acm2018code}
\BIBentryALTinterwordspacing
{Association for Computing Machinery}, ``{ACM Code of Ethics and Professional
  Conduct},'' {ACM}, 2018. [Online]. Available:
  \url{https://www.acm.org/code-of-ethics}
\BIBentrySTDinterwordspacing

\bibitem{abet2026criteria}
\BIBentryALTinterwordspacing
``{Criteria for Accrediting Engineering Programs, 2026--2027},'' Engineering
  Accreditation Commission, ABET, 2026, accessed 2026-10-09. [Online].
  Available: \url{https://www.abet.org/accreditation/accreditation-criteria/}
\BIBentrySTDinterwordspacing

\bibitem{downey2012local}
G.~L. Downey, ``The local engineer: Normative holism in engineering
  formation,'' in \emph{Engineering, Development and Philosophy: American,
  Chinese and European Perspectives}.\hskip 1em plus 0.5em minus 0.4em\relax
  Springer, 2012.

\bibitem{prince2006inductive}
M.~J. Prince and R.~M. Felder, ``{Inductive Teaching and Learning Methods:
  Definitions, Comparisons, and Research Bases},'' \emph{Journal of Engineering
  Education}, vol.~95, no.~2, 2006.

\bibitem{omg2017uml}
\BIBentryALTinterwordspacing
{Object Management Group}, ``{OMG} {Unified} {Modeling} {Language} ({UML}),
  {Version} 2.5.1,'' Object Management Group, OMG Specification
  formal/17-12-05, 2017. [Online]. Available:
  \url{https://www.omg.org/spec/UML/2.5.1}
\BIBentrySTDinterwordspacing

\bibitem{omg2025sysml}
\BIBentryALTinterwordspacing
------, ``{OMG} {Systems} {Modeling} {Language} ({SysML}), {Version} 2.0,''
  Object Management Group, OMG Specification formal/26-03-02, 2025. [Online].
  Available: \url{https://www.omg.org/spec/SysML/2.0}
\BIBentrySTDinterwordspacing

\bibitem{krusche2020modeling}
S.~Krusche, N.~von Frankenberg \emph{et~al.}, ``An interactive learning method
  to engage students in modeling,'' in \emph{{ICSE-SEET}}.\hskip 1em plus 0.5em
  minus 0.4em\relax ACM, 2020, pp. 12--22.

\bibitem{chandra2024mbse}
K.~Chandra, S.~Kraemer \emph{et~al.}, ``Integrating model-based systems
  engineering and systems thinking skills in engineering courses,'' in
  \emph{{ASEE}}.\hskip 1em plus 0.5em minus 0.4em\relax ASEE, 2024.

\bibitem{petre2013uml}
M.~Petre, ``{UML} in practice,'' in \emph{{ICSE}}.\hskip 1em plus 0.5em minus
  0.4em\relax IEEE, 2013, pp. 722--731.

\bibitem{doj2024adaTitleII}
{U.S. Department of Justice}, ``{Nondiscrimination on the Basis of Disability;
  Accessibility of Web Information and Services of State and Local Government
  Entities},'' Federal Register, 89 FR 31320, 2024, final rule, April 24, 2024.

\bibitem{eu2024aiAct}
{European Parliament and Council of the European Union}, ``{Regulation (EU)
  2024/1689 Laying Down Harmonised Rules on Artificial Intelligence},''
  Official Journal of the European Union, 2024, {Artificial Intelligence Act}.

\bibitem{eu2024cyberResilienceAct}
------, ``{Regulation (EU) 2024/2847 on Horizontal Cybersecurity Requirements
  for Products with Digital Elements},'' Official Journal of the European
  Union, 2024, {Cyber Resilience Act}.

\bibitem{sec2023cybersecurity}
{U.S. Securities and Exchange Commission}, ``{Cybersecurity Risk Management,
  Strategy, Governance, and Incident Disclosure},'' Federal Register, 88 FR
  51896, 2023, final rule, August 4, 2023.

\bibitem{ohmann2025oral}
P.~Ohmann and E.~Novak, ``{A Multi-Institutional Assessment of Oral Exams in
  Software Courses},'' in \emph{{SIGCSE}}.\hskip 1em plus 0.5em minus
  0.4em\relax ACM, 2025.

\bibitem{mitAIeducation}
\BIBentryALTinterwordspacing
{MIT Ad Hoc Committee on AI Use in Teaching, Learning, and Research Training},
  ``{AI and Education},'' Massachusetts Institute of Technology, Tech. Rep.,
  Aug. 2026. [Online]. Available: \url{https://aiandeducation.mit.edu/report/}
\BIBentrySTDinterwordspacing

\bibitem{fuggetta1993case}
A.~Fuggetta, ``A classification of {CASE} technology,'' \emph{Computer}, 1993.

\bibitem{omg2025kerml}
\BIBentryALTinterwordspacing
{Object Management Group}, ``{KerML}: {Kernel} {Modeling} {Language}, {Version}
  1.0,'' Object Management Group, OMG Specification formal/26-03-01, 2025.
  [Online]. Available: \url{https://www.omg.org/spec/KerML/1.0}
\BIBentrySTDinterwordspacing

\bibitem{alfonso2024besser}
I.~Alfonso, A.~Conrardy \emph{et~al.}, ``Building {BESSER}: An open-source
  low-code platform,'' in \emph{Enterprise, Business-Process and Information
  Systems Modeling ({BPMDS}/{EMMSAD} 2024)}.\hskip 1em plus 0.5em minus
  0.4em\relax Springer, 2024.

\bibitem{liebel2017modeling}
G.~Liebel, O.~Badreddin \emph{et~al.}, ``Model driven software engineering in
  education: A multi-case study on perception of tools and {UML},'' in
  \emph{{CSEE\&T}}.\hskip 1em plus 0.5em minus 0.4em\relax IEEE, 2017, pp.
  124--133.

\bibitem{zschaler2025tools}
S.~Zschaler, T.~C. Lethbridge \emph{et~al.}, ``What do we need from modeling
  tools for teaching? a survey of the community of higher-education modeling
  teachers,'' \emph{{SoSyM}}, 2025.

\bibitem{spolsky2002leaky}
\BIBentryALTinterwordspacing
J.~Spolsky, ``{The Law of Leaky Abstractions},'' 2002, {Joel on Software}.
  [Online]. Available:
  \url{https://www.joelonsoftware.com/2002/11/11/the-law-of-leaky-abstractions/}
\BIBentrySTDinterwordspacing

\bibitem{bainbridge1983ironies}
L.~Bainbridge, ``{Ironies of Automation},'' \emph{Automatica}, vol.~19, no.~6,
  1983.

\bibitem{hassan2026ainative}
A.~E. Hassan, G.~A. Oliva \emph{et~al.}, ``{Towards AI-Native Software
  Engineering (SE 3.0): A Vision and a Challenge Roadmap},'' \emph{ACM TOSEM},
  2026.

\bibitem{davis2026mage}
J.~C. Davis, K.~Kalu \emph{et~al.}, ``{Model-Based Agentic Software
  Engineering},'' \emph{arXiv:2608.25174}, 2026.

\bibitem{davis2026cheapcode}
J.~C. Davis, P.~C. Amusuo \emph{et~al.}, ``{Cheap Code, Costly Judgment: A Case
  Study on Governable Agentic Software Engineering},'' \emph{arXiv:2607.01087},
  2026.

\bibitem{monperrus2026end}
M.~Monperrus, ``The end of code review: Coding agents supersede human
  inspection,'' \emph{arXiv:2606.13175}, 2026.

\bibitem{tantithamthavorn2026agentic}
\BIBentryALTinterwordspacing
K.~Tantithamthavorn, \emph{{Agentic Software Engineering: A Practical Guide for
  the AI-Native Engineer}}, 2026, open-access textbook. [Online]. Available:
  \url{https://book.agentic-swe.dev/}
\BIBentrySTDinterwordspacing

\bibitem{hassan2026agentic}
\BIBentryALTinterwordspacing
A.~E. Hassan, \emph{{Agentic Software Engineering: The Future of Code}}, 2026,
  online book. [Online]. Available: \url{https://agenticse-book.github.io/}
\BIBentrySTDinterwordspacing

\bibitem{agbo2025computing}
F.~J. Agbo, C.~Olivia \emph{et~al.}, ``Computing education using generative
  artificial intelligence tools: A systematic literature review,''
  \emph{Computers and Education Open}, vol.~9, 2025.

\bibitem{vierhauser2024emerging}
M.~Vierhauser, I.~Groher \emph{et~al.}, ``Towards integrating emerging {AI}
  applications in {SE} education,'' in \emph{{CSEE\&T}}, 2024.

\bibitem{roy2025integration}
N.~Roy, O.~Horielko \emph{et~al.}, ``Integrating {AI} tools in advanced
  computer science curricula: A case study of course redesign,'' in
  \emph{{CompEd}}, 2025.

\bibitem{fein2026aidd}
B.~Fein, G.~Fraser \emph{et~al.}, ``{AI}-driven software development: A new
  course concept and assessment model for the era of large language models,''
  in \emph{{ICSE-SEET}}, 2026, pp. 386--396.

\bibitem{garousi2026guide}
V.~Garousi, Z.~Jafarov \emph{et~al.}, ``Encouraging responsible {GenAI} use in
  software engineering education: A design-oriented model,'' \emph{{JSS}},
  2026.

\bibitem{mahmoud2026judgment}
Q.~H. Mahmoud, ``Judgment-centred software engineering education: A post-hype
  review and framework for {AI}-augmented learning,'' 2026.

\bibitem{carberry2014exploring}
A.~R. Carberry and A.~F. McKenna, ``Exploring student conceptions of modeling
  and modeling uses in engineering design,'' \emph{Journal of Engineering
  Education}, vol. 103, no.~1, pp. 77--91, 2014.

\bibitem{nagel2011teaching}
R.~L. Nagel and M.~R. Bohm, ``On teaching functionality and functional modeling
  in an engineering curriculum,'' in \emph{{IDETC/CIE}}, 2011.

\end{thebibliography}

\end{document}